\documentclass[12pt,a4paper]{article}
\usepackage{graphicx,amsmath,amssymb}
\usepackage[margin=2.5cm]{geometry}
\usepackage{cite}
\usepackage[colorlinks=true,linkcolor=blue,citecolor=blue,urlcolor=blue,linktocpage=true]{hyperref}
\hypersetup{pdftitle={Information measures for a Dirac field with semitransparent defects},pdfauthor={Nicolás Abate, Aitor Fernández, César D. Fosco}}
\newcommand{\dd}{\mathop{}\!\mathrm{d}}
\newcommand{\expval}[1]{\left\langle #1\right\rangle}
\DeclareMathOperator{\tr}{tr}
\newcommand{\of}[1]{\left(#1\right)}
\newcommand{\off}[1]{\left[#1\right]}
\def\be{\begin{equation}}
\def\ee{\end{equation}}

\numberwithin{equation}{section}

\begin{document}
\title{\bf Information measures for a Dirac field in 1+1 dimensions with 
semitransparent defects
\vskip 0.5cm}
\author{Nicol\'as Abate, Aitor Fern\'andez, C\'esar D. Fosco\\
{\normalsize\it Centro At\'omico Bariloche and Instituto Balseiro}\\
{\normalsize\it CNEA and UNCuyo}\\
{\normalsize\it R8402AGP S.\ C.\ de Bariloche, Argentina.} }
\date{}
\maketitle

\bigskip

\begin{abstract}
We compute the defect contribution to the R\'enyi and von Neumann entropies of a massless Dirac field in $1+1$ dimensions. For a union of intervals whose endpoints lie away from a single semitransparent defect, we express this contribution as a Fredholm determinant on the defect worldline, whose coupling enters only through the reflection probability. The result reduces to a known explicit expression in terms of the interval endpoints for perfect reflection. We show that the mutual information encodes data from the semitransparent defect in its long-distance limit, and that it captures the decoupling of the two half-lines in the perfectly reflecting case. For two defects of equal coupling magnitude, the relative sign of the couplings sets the phase of a round trip between them. To second order in the coupling, the interference contribution to the entropy is nonpositive for equal signs and nonnegative for opposite signs, in agreement with the signs of the corresponding Casimir forces. This correspondence does not extend to strong coupling: at perfect reflection, for an interval outside the pair, the nearer defect screens the farther one, and the interference contribution is positive in both configurations.
\end{abstract}

\newpage

\tableofcontents

\section{Introduction}\label{sec:intro}

The entanglement entropy of an interval of length $\ell$ in a conformal field theory (CFT) in $1+1$ dimensions follows the universal logarithmic term $S=\frac{c}{3}\log(\ell/\epsilon)$, where $c$ is the central charge and $\epsilon$ an ultraviolet cutoff \cite{HLW,CalabreseCardy}. For a Dirac field, this result, as well as the entropies of regions with several components and the corresponding mutual information, can be derived from the properties of fermionic determinants in the presence of external vortex fields \cite{CFH,CH2009}. The presence of a boundary or of a defect modifies this picture. For a perfectly reflecting wall the entropy of an interval follows from the theory on the half-line \cite{MintchevTonni,Rottoli:2022plr}, while a scale-invariant, partially transmitting defect interpolates between the transparent and the reflecting limits, and it has been studied mostly for regions adjacent to or symmetrically placed around it \cite{EislerPeschel,Mintchev:2020jhc,Kruthoff:2021vgv}.

In this paper we consider semitransparent $\delta$-like defects of the kind introduced in \cite{FoscoFernandez}, coupled to a massless Dirac field, and we evaluate their contribution to the entanglement entropy of a region whose endpoints lie away from the defects. Most of the analysis deals with a single defect, and a region which is the union of an arbitrary number of intervals. In the last part we consider two defects, in order to study the effect of the relative sign between their couplings. The question is suggested by the Casimir effect, where the sign of the force is determined by the behavior of the configuration under a reflection: mirror images attract for a scalar or electromagnetic field \cite{KennethKlich}, while for a Dirac field a configuration which is odd under the reflection yields repulsion \cite{FoscoFernandez,FernandezFoscoHansen}.

This article is organized as follows. Section~\ref{sec:potencial} introduces the model and fixes the scattering conventions, and Sec.~\ref{sec:renyies} introduces the replica construction. We derive the single-defect determinant formula for the entropy in Sec.~\ref{sec:determinant}. This is one of the main results of our work and in this section we also check that it reproduces the known limits previously reported in the literature. In Sec.~\ref{sec:MI} we apply the formula for two intervals in order to compute the mutual information, and analyze interference between two defects in Sec.~\ref{sec:two_defects}. The appendices contain the operator reduction that leads to the single-defect determinant formula, and the lattice calculation that serves as a cross-check of our computations as we show in Fig.~\ref{fig:FvsEta}.

\section{The model}\label{sec:potencial}
The system we consider consists of a massless Dirac field in the presence of a $\delta$-like defect, in $(1+1)$-dimensional Minkowski spacetime. The action for the field is
\begin{equation}\label{eq:accion}
    \mathcal{S}[\psi,\bar\psi]=\int\dd t\dd x~\bar\psi(t,x)\Big(i\gamma^\mu\partial_\mu-g\,\delta(x)\Big)\psi(t,x).
\end{equation}
We introduce a second defect in Sec.~\ref{sec:two_defects}.

The point interaction makes the spinor discontinuous at the origin. Using the representation $\gamma^\mu=(\sigma_1,-i\sigma_2)$ and the symmetric prescription $\psi(t,0)=\frac{1}{2}\big(\psi(t,0^+)+\psi(t,0^-)\big)$, for $g\ne\pm2$ the matching condition is $\psi(t,0^+)=U(g)\psi(t,0^-)$, with
\begin{equation}\label{salto}
    U(g)=\frac{1+g^2/4}{1-g^2/4}\mathbf{1}+\frac{ig}{1-g^2/4}\gamma^1=\frac{2+g}{2-g}P_++\frac{2-g}{2+g}P_-\,,\qquad P_\pm=\frac{1}{2}\of{1\pm i\gamma^1}\,,
\end{equation}
which is Hermitian and satisfies $U(g)^{-1}=U(-g)$. The corresponding reflection and transmission coefficients are\footnote{Different prescriptions for the $\delta$-potential regularization give different relations between the coupling and the reflection and transmission coefficients. Ultimately, these coefficients are the physically meaningful quantities appearing in the scattering matrix.}
\begin{align}\label{eq:reflection}
    \rho(g)&=\frac{-ig}{1+g^2/4}\,,\\
    \tau(g)&=\frac{1-g^2/4}{1+g^2/4}\,,\label{eq:transmission}
\end{align}
which are independent of the momentum and satisfy $|\rho|^2+|\tau|^2=1$. For $|g|=2$ ($|\rho|=1$) the reflection is total. At $g=2$, the undivided jump equation $(1-i g\gamma^1/2)\psi(0^+)=(1+i g\gamma^1/2)\psi(0^-)$ gives $P_-\psi(0^+)=P_+\psi(0^-)=0$. At $g=-2$ the projectors are interchanged. In each case the normal current vanishes on either side.

The matching condition renders the energy transfer through the defect continuous for any $g$. Namely, the stress tensor satisfies
\be 
T_{xt}(0^-)=T_{xt}(0^+)\,,
\ee
where $T_{xt}=(i/2)[(\partial_t\bar\psi)\gamma_1\psi-\bar\psi\gamma_1(\partial_t\psi)]$. This is Cardy's condition in $1+1$ dimensions \cite{Cardy:2004hm,Nakayama:2012ed}, which, given that the bulk theory is a CFT and that $g$ is dimensionless, establishes the exactly marginal nature of the defect. 

\section{Replicas, vortices and defects}\label{sec:renyies}

The R\'enyi entropy of order $n$ of a region $V$ is defined as
\begin{equation}\label{eq:RE_def}
    S_n(V)=\frac{1}{1-n}\log\tr\varrho_V^n\,,
\end{equation}
where $\varrho_V$ is the reduced density matrix of region $V$, obtained by tracing out the degrees of freedom in its complement. A standard approach for evaluating this quantity is the so-called replica trick, which consists in taking $n$ copies of the original theory. In this setting, $\mathrm{tr}\varrho^n_V$ for integer $n\geq2$ is computed by the replica path integral that joins the upper and lower banks of a cut along $V$ at Euclidean time zero. We choose the fermionic sewing convention
\be\label{eq:replica_bc}
 \psi_j(x^+)=\psi_{j+1}(x^-),\qquad
 \psi_{n+1}=(-1)^{n-1}\psi_1,\qquad x\in V .
\ee
The Fourier modes $\tilde\psi_k=n^{-1/2}\sum_{j=1}^n e^{-2\pi i k j/n}\psi_j$, with $k=-(n-1)/2,\ldots,(n-1)/2$ in unit steps, therefore obey
\be\label{eq:replica_bc_fermion}
 \tilde\psi_k(x^+)=e^{2\pi i k/n}\tilde\psi_k(x^-),
\ee
where $V=\bigcup_{i=1}^N(u_i,v_i)$ is a collection of $N$ intervals. The defect term in \eqref{eq:accion} is the same for every replica and invariant under global $U(1)$ transformations. It therefore commutes with the replica Fourier transformation, and each $\tilde\psi_k$ is coupled to the defects in the same way as the original field. Acquiring a phase when going around a point is an Aharonov--Bohm effect, so that condition \eqref{eq:replica_bc_fermion} can be implemented by coupling the field to an external gauge field $A^{(k)}$, with vortices at the endpoints of the intervals in $V$. Its explicit form is given in Sec.~\ref{sec:propagator}.

When the vortex field has been introduced, the replicated Euclidean partition function in the presence of the coupling $g$ factorizes across the copies as $\prod_k Z_g[A^{(k)}]$. Thus, replacing this in \eqref{eq:RE_def}, the R\'enyi entropy of order $n$ for the defect with reflection coefficient $\rho$ and the collection of intervals $V$ becomes
\begin{equation}\label{eq:renyi_N_V}
    S_n(\rho,V)=\frac{1}{1-n}\sum_k\log\frac{Z_g[A^{(k)}]}{Z_g[0]}.
 \end{equation}
The entanglement entropy is obtained from an expression which can be analytically continued in $n$, by taking the limit
\begin{equation}
    S_\text{EE}(\rho,V)=\lim_{n\to1}S_n(\rho,V)\,.
\end{equation}
In Sec.~\ref{sec:twist} we evaluate this entropy directly from the spectrum of the restricted one-particle correlator, using \cite{Casini:2009sr}
\be \label{eq:SvsC}
S_{\mathrm{EE}}(\rho,V)=-\mathrm{Tr}\of{C_V\log C_V+(1-C_V)\log(1-C_V)},
\ee
where $(C_V)_{ab}(x,y)=\langle\psi_b^\dagger(y)\psi_a(x)\rangle$ for $x,y\in V$ is the field correlator restricted to the region at equal time. 

We suppress the common, regulator-dependent additive constant per interval in the absolute entropies of the model \eqref{eq:accion}. For a single defect and a single interval $V=(u,v)$, with $0<u<v$, scale invariance implies that the contribution of the defect to the R\'enyi entropy depends on the interval only through the cross-ratio $\eta=4uv/(u+v)^2$,
\begin{equation}\label{eq:scaling}
    S_n\big(\rho,(u,v)\big)=\frac{n+1}{6n}\log\left(\frac{v-u}{\epsilon}\right)+F_n(|\rho|;\eta)\,.
\end{equation}
The function $F_n$ is known in two cases: $F_n(0;\eta)=0$ for a transparent defect, and $F_n(1;\eta)=\frac{n+1}{12n}\log\eta$ for a perfectly reflecting one. The limit $n\to1$ gives the entanglement entropy in terms of $F\equiv F_1$. For more general regions $V$, when $|\rho|=0$ the entropies were computed in \cite{CFH}, while the totally reflecting case $|\rho|=1$ can be obtained from the former by an ``unfolding trick'' \cite{Rottoli:2022plr}. For $V=(-v,-u)\cup(u,v)$, the entropy of the union is independent of the transmission \cite{Mintchev:2020jhc}, and it is given by twice the single-interval half-line entropy in \eqref{eq:scaling} evaluated at $|\rho|=1$.

\section{Entropies from functional determinants}\label{sec:determinant}

Dividing each replica-sector partition function by its defect-free counterpart separates the known bulk contribution from the change induced by the defect,
\begin{equation}
    S_n(\rho,V)=S_n(0,V)+\Delta S_n(\rho,V)\,.
\end{equation}
The first term is known \cite{CFH,CH2009}. The contribution of the defect is
\begin{align}\label{eq:RE_fs}
    \Delta S_n(\rho,V)&=\frac{1}{1-n}\sum_k\log\frac{Z_{g}[A^{(k)}]/Z_0[A^{(k)}]}{Z_g[0]/Z_0[0]}\notag\\
    &=\frac{1}{1-n}\sum_k\log\frac{f_k(g,V)}{f_0(g,V)}\,,
\end{align}
where
\begin{equation} \label{eq:f_k}
f_k(g,V)\equiv\frac{Z_{g}[A^{(k)}]}{Z_0[A^{(k)}]}=\mathrm{Det}\of{\mathbf{1}+gG_k\delta_0}\,.
\end{equation}
Here $G_k$ is the propagator of the Dirac field in the presence of the external vortex field that is used to implement the replica trick sewing conditions, which is exactly known in $1+1$ dimensions (see Sec.~\ref{sec:propagator}), and $\delta_0$ denotes the multiplication by $\delta(x_1)$. The denominator in \eqref{eq:RE_fs} is the same quantity for a vanishing gauge field, which corresponds to $k=0$.

\subsection{Vortex-dressed propagator}\label{sec:propagator}

In Euclidean spacetime, with $x=(x_0,x_1)$, the propagator in the presence of an external gauge field $A_\mu$ is
\begin{equation}\label{propagador_A}
    G_A(x;y)\equiv\expval{\psi(x)\bar\psi(y)}_{A}=\frac{\int\mathcal{D}\psi\mathcal{D}\bar\psi~\psi(x)\bar\psi(y)~e^{-\mathcal{S}[\psi,\bar\psi,A]}}{\int\mathcal{D}\psi\mathcal{D}\bar\psi~e^{-\mathcal{S}[\psi,\bar\psi,A]}}\,,
\end{equation}
where the action is
\begin{equation}
    \mathcal{S}[\psi,\bar\psi,A]=\int \dd^2x~\bar\psi\gamma^\text{E}_\mu(\partial_\mu-iA_\mu)\psi\,.
\end{equation}
In two Euclidean dimensions the gauge field can be decomposed as $A_\mu=\partial_\mu\phi+\epsilon_{\mu\nu}\partial_\nu\chi$, and \eqref{propagador_A} can then be written in terms of the fields $\phi$ and $\chi$. Under the change of integration variables
\begin{align}
    \psi&\to e^{i\phi+\chi\gamma_5}\psi\,,\\
    \bar\psi&\to\bar\psi~ e^{-i\phi+\chi\gamma_5}\,,
\end{align}
the Jacobian is independent of the fermionic fields and cancels between numerator and denominator. Moreover, because of the relation $\gamma_\mu\epsilon_{\mu\nu}=i\gamma_5\gamma_\nu$,\footnote{We use the representation $\gamma^\text{E}_\mu=(\sigma_1,\sigma_2)$, $\gamma^\text{E}_5=-i\gamma^\text{E}_0\gamma^\text{E}_1=\sigma_3$ for the Euclidean Dirac matrices and $\epsilon_{01}=-\epsilon_{10}=1$.}  the gauge field is removed from the action, $\mathcal{S}[\psi,\bar\psi,A]\to \mathcal{S}[\psi,\bar\psi,0]$. The remaining functional integral is the one for the free propagator $G_0$, so that
\begin{equation}
    G_{(\phi,\chi)}(x;y)=e^{i\phi(x)+\chi(x)\gamma_5}G_0(x-y)e^{-i\phi(y)+\chi(y)\gamma_5}\,.
\end{equation}

This holds for any gauge field in two dimensions. Here we need the one that implements the conditions \eqref{eq:replica_bc_fermion}, namely, a gauge field with vanishing field strength away from the endpoints of the intervals, and with circulations
\begin{equation}
    \oint\limits_{\mathcal C_{u_i}}\dd x_\mu\,A_\mu=\frac{2\pi k}{n}\,,\qquad
    \oint\limits_{\mathcal C_{v_i}}\dd x_\mu\,A_\mu=-\frac{2\pi k}{n}\,,
\end{equation}
where $\mathcal C_{u_i}$ and $\mathcal C_{v_i}$ are small counterclockwise oriented circles around the points $(0,u_i)$ and $(0,v_i)$, respectively. This is the field of point-like vortices of flux $\pm k/n$ at the endpoints of the intervals, and it corresponds to
\begin{equation}\label{eq:chi}
    \phi(x)=0\,,\qquad
    \chi(x)=\frac{k}{n}\sum_{i=1}^N\log\frac{|x-(0,v_i)|}{|x-(0,u_i)|}\equiv\chi_k(x)\,.
\end{equation}
The dressed propagator is then
\begin{equation}\label{eq:dressed}
    G_k(x;y)=e^{\chi_k(x)\gamma_5}\,\frac{(x-y)_\mu\gamma_\mu}{2\pi(x-y)^2}\,e^{\chi_k(y)\gamma_5}\,,
\end{equation}
where we have used the explicit form of the free massless propagator.

To end this subsection, let us enumerate three properties of the vortex field that will be useful in what follows. First, note that it is additive region-wise, that is
\be \label{eq:additivity}
\chi_k^{V}=\sum_{i=1}^N\chi_k^{(u_i,v_i)}\,.
\ee
Second, denoting $V'=(-\infty,u_1)\cup\bigcup_{i=1}^{N-1}(v_i,u_{i+1})\cup(v_N,+\infty)$ the region complementary to $V=\bigcup_{i=1}^{N}(u_i,v_i)$, with $u_1<v_1<\dots<u_N<v_N$, it turns out that
\be 
\chi^{V'}_k(x)=-\chi_k^V(x)=\chi_{-k}^V(x)\,.
\ee
Since the sum over replicas in \eqref{eq:RE_fs} is symmetric under $k\to-k$, this makes explicit that $S_n(\rho,V)=S_n(\rho,V')$ continues to hold in the presence of the defect. Third, for single intervals $(u,v)$ the rescaling $z=x/u$ renders $\chi_k$ a function of $z$ and $v/u$ alone. Since
\be \label{eq:eta_dependence}
\frac{v}{u}=\frac{1+\sqrt{1-\eta}}{1-\sqrt{1-\eta}}\,,
\ee
with $\eta=4uv/(u+v)^2$, $\chi_k$ depends on the interval only through $\eta$.

\subsection{R\'enyi entropies}\label{sec:single}

The calculations of this section are presented in greater detail in App.~\ref{app:hankel}; here, we provide only an outline of the computation. Restricting the propagator to $x_1=0$ reduces the determinant to one over spinors on the defect worldline. The symmetric prescription at the defect gives a principal value for the kernel $1/[\pi(t-t')]$ of the Hilbert transform $\mathcal H$. On the worldline the two diagonal spinor blocks of $G_k$ vanish. Taking the Schur complement of one spinor block in $1+gG_k$ therefore gives the scalar operator $1-g^2 K_k/4$, with
\be\label{eq:F_k}
 K_k=e^{\chi_k}\mathcal H e^{-2\chi_k}\mathcal H e^{\chi_k},
 \qquad \chi_k(t)\equiv\chi_k(t,0).
\ee
In the absence of vortices $K_0=\mathcal H^2=-1$. Dividing by the zero-flux expression before taking the determinant gives
\be\label{eq:lambda}
 \Delta S_n(\rho,V)=\frac{1}{1-n}\sum_k
 \log\mathrm{Det}\big[1-\lambda(1+K_k)\big],
 \qquad \lambda=\frac{g^2/4}{1+g^2/4}.
\ee
For a single interval to the right of the defect, the change of variable $t=us$ leaves $\mathcal H$ invariant, and, by \eqref{eq:eta_dependence}, $\Delta S_n$ depends on the interval only through $\eta$, as in \eqref{eq:scaling}.

The expression \eqref{eq:lambda} is exact in $g$ for every integer $n\geq2$, and it can be further reduced. By means of a Cayley transformation, the worldline of the defect is mapped to the unit circle, parametrized by an angle $\phi$. Let $\Pi_+$ be the projector onto the span of the functions $e^{im\phi}$ with $m\geq0$, and $\Pi_-=1-\Pi_+$. They correspond, respectively, to the positive and negative frequencies on the worldline. We define the Hankel operators
\be \label{eq:XY}
X_k=\Pi_-\,e^{2\chi_k}\,\Pi_+\,,\qquad Y_k=\Pi_+\,e^{-2\chi_k}\,\Pi_-\,,
\ee
where the factors $e^{\pm2\chi_k}$ are multiplication operators, with $\chi_k$ composed with the Cayley transformation. Then \eqref{eq:lambda} is equivalent to
\be \label{eq:RE_hankel}
\Delta S_n(\rho,V)=\frac{1}{1-n}\sum_k\log\mathrm{Det}\of{\Pi_+-|\rho|^2\,Y_kX_k},
\ee
with $\rho$ the reflection coefficient \eqref{eq:reflection}. Here $\Pi_+$ denotes the identity on its range, the space on which the determinant is taken. The contribution of the defect to the R\'enyi entropies thus depends on the coupling only through the reflection probability $|\rho|^2$. 

This representation admits a closed form in the perfectly reflecting case $|\rho|=1$. For that value of the coupling the operator inside the determinant becomes
\be \label{eq:toeplitz}
\Pi_+-Y_kX_k=\Pi_+\,e^{-2\chi_k}\,\Pi_+\,e^{2\chi_k}\,\Pi_+\,,
\ee
which is a product of the form $T(\mathcal M^{-1})T(\mathcal M)$, where $T(\mathcal M)=\Pi_+\mathcal M\Pi_+$ is the Toeplitz operator with symbol $\mathcal M=e^{2\chi_k}$, a multiplication operator on the circle. The Szeg\H{o}--Widom theorem \cite{Widom1976} applies to operators of this kind and yields
\be \label{eq:SW_chi}
\log\mathrm{Det}\of{\Pi_+-Y_kX_k}=4\sum_{m=1}^\infty m(\widehat{\chi_k})_m^2\,,
\ee
where
\be \label{eq:chi_m}
(\widehat{\chi_k})_m=\frac{k}{n}\,\frac{(-1)^{m+1}}{2|m|}\sum_{j=1}^{2N}\sigma_j\of{\frac{|x_j|-1}{|x_j|+1}}^{|m|}\,,\quad m\neq0\,,
\ee
are the Fourier coefficients of $\chi_k$ on the circle [see \eqref{eq:chi_fourier}]. Here $x_{2j-1}=u_j$ and $x_{2j}=v_j$ are the endpoints of the intervals in $V$, and $\sigma_{2j-1}=-1$, $\sigma_{2j}=1$. Inserting this into \eqref{eq:RE_hankel}, and using $\sum_k(k/n)^2=(n^2-1)/(12n)$, one gets
\be \label{eq:RE_g2}
\Delta S_n(|\rho|=1,V)=\frac{n+1}{12n}\sum_{i,j=1}^{2N}\sigma_i\sigma_j\log\frac{|x_i|+|x_j|}{\epsilon}.
\ee
The reference length $\epsilon$ cancels from the image sum because $\sum_i\sigma_i=0$. Adding the defect-free term for $0<u_1<\dots<v_N$ (or equivalently $u_1<\dots<v_N<0$) recovers the expression found in \cite{Rottoli:2022plr}. Moreover, for a single interval $V=(u,v)$, with $0<u<v$, the sum equals $\log\big(4uv/(u+v)^2\big)$ and \eqref{eq:RE_g2} becomes $\frac{n+1}{12n}\log\eta$ reproducing the function $F_n(1;\eta)$ of \eqref{eq:scaling}.

The defect contribution to the R\'enyi entropies \eqref{eq:RE_hankel} has an interesting symmetry, inherited from the vortex field on the worldline, which has also been noted previously in \cite{Kruthoff:2021vgv}. Namely, for single intervals one has $\chi_k^{(u,v)}(t)=\chi_k^{(-u,v)}(t)=\chi_k^{(u,-v)}(t)$, and this extends to arbitrary regions due to the additivity property \eqref{eq:additivity}. Thus, $\Delta S_n$ is invariant under reflections through the defect of each interval's endpoint, which is a nontrivial identity not guaranteed by conformal invariance alone. The mappings $(u,v)\to(-u,v)$ and $(u,v)\to(u,-v)$ correspond to $\eta\to\eta/(\eta-1)$, resembling the transformation law of cross-ratios under the modular group on the torus. 

\subsection{Twist operators and entanglement entropy}\label{sec:twist}

The ratio of partition functions in \eqref{eq:renyi_N_V} has a simple interpretation. For real flux $\alpha$ with $|\alpha|<1/2$, it is the Euclidean representation of the expectation value of the twist operator associated with the region $V$ \cite{CFH},
\begin{equation}\label{eq:twist}
    \frac{Z_g[A^{(\alpha)}]}{Z_g[0]}=\expval{e^{2\pi i\alpha Q_V}}_g\,,
\end{equation}
where $Q_V=\sum_i\int_{u_i}^{v_i}\dd x\,\bar\psi\gamma_0\psi$ is the charge in $V$, the expectation value is taken in the ground state of the system with the defect, and $A^{(\alpha)}$ is the gauge field of Sec.~\ref{sec:propagator} with $k/n$ replaced by $\alpha$. The R\'enyi entropies correspond to the values $\alpha=k/n$. The determinants appearing in \eqref{eq:lambda} and \eqref{eq:RE_hankel} extend to complex flux $\alpha$ with $|\!\operatorname{Re}\alpha|<1/2$, and they give the ratio between \eqref{eq:twist} for a defect of coupling $g$ and for the free field,
\be \label{eq:twists_hankel}
\mathrm{Det}\of{\Pi_+-|\rho|^2\,Y_\alpha X_\alpha}=\frac{\langle e^{2\pi i\alpha Q_V}\rangle_g}{\langle e^{2\pi i\alpha Q_V}\rangle_0}\,,
\ee
where $X_\alpha$ and $Y_\alpha$ are defined as in \eqref{eq:XY} for a vortex field with flux $\alpha$. 

With a common ultraviolet regulator, each occupation eigenvalue $\nu$ contributes the factor $1-\nu+\nu e^{2\pi i\alpha}$. The product over modes gives \cite{Casini:2009sr,Goldstein:2017bua}
\be 
\langle e^{2\pi i\alpha Q_V}\rangle_g=\mathrm{Det}\of{1+(e^{2\pi i\alpha}-1)\,C_V}.
\ee
This can be related to the entanglement entropy through the following identity
\be \label{eq:identity}
\frac{\pi}{2}\int\frac{\mathrm{d}\beta}{\sinh^2(\pi\beta)}\log\of{1+(e^{-2\pi\beta}-1)\nu}=-\nu\log\nu-(1-\nu)\log(1-\nu)\,,
\ee
where the integral runs over the real line. To see the principal-value prescription explicitly, pair the contributions at $\beta$ and $-\beta$. Their logarithms sum to $\log[1+4\nu(1-\nu)\sinh^2(\pi\beta)]$, which vanishes quadratically at the origin. Integration by parts gives the binary entropy on the right. Summing this identity over the spectrum of $C_V$ and subtracting the defect-free result gives
\be \label{eq:F_hankel}
\Delta S_{\mathrm{EE}}(\rho,V)=\frac{\pi}{2}\int\frac{\mathrm{d}\beta}{\sinh^2(\pi\beta)}\log\mathrm{Det}\of{\Pi_+-|\rho|^2X_{i\beta}^\dagger X_{i\beta}},
\ee
where we used that $Y_{i\beta}=X_{i\beta}^\dagger$. This is the counterpart, for the entanglement entropy, of \eqref{eq:RE_hankel} for R\'enyi entropies. 

The representation \eqref{eq:F_hankel} also admits a closed expression for the perfectly reflecting case $|\rho|=1$, in complete analogy with that for R\'enyi entropies. Using \eqref{eq:SW_chi} and \eqref{eq:chi_m} for imaginary flux $\alpha=i\beta$, together with $(\pi/2)\int_{-\infty}^{\infty}\mathrm{d}\beta\,\beta^2/\sinh^2(\pi\beta)=1/6$, one obtains precisely \eqref{eq:RE_g2} evaluated at $n=1$. We remark that we arrived at this expression without an analytic continuation of the R\'enyi index $n$.

\begin{figure}[htbp]
    \centering
    \includegraphics[width=0.8\linewidth]{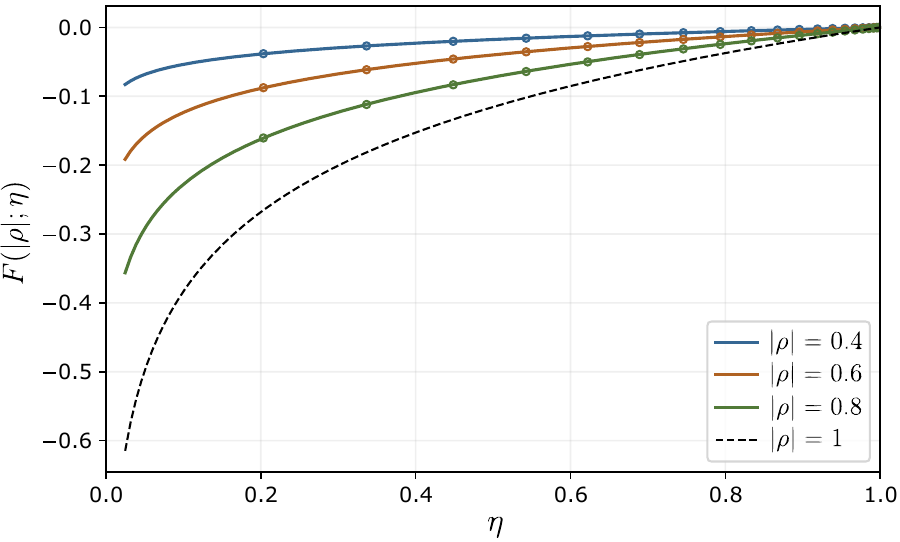}
        \caption{Single-interval von Neumann entropy correction. Solid curves give \eqref{eq:F_hankel}; the dashed curve is $\log(\eta)/6$. Circles give the lattice results for $N_{\rm max}=4000$, $j_{\max}=176$, and $j_{\min}=10,18,\ldots,162$, with the two-site-placement average described in App.~\ref{app:lattice}.}
    \label{fig:FvsEta}
\end{figure}

Figure~\ref{fig:FvsEta} compares the determinant for a single interval with independent lattice calculations. The circles are obtained by diagonalizing the lattice Hamiltonian of App.~\ref{app:lattice}.

\section{Mutual information}\label{sec:MI}

In this section we specialize to two-interval regions $V=A\cup B$ with $A=(u_1,v_1)$ and $B=(u_2,v_2)$. We apply the results from Sec.~\ref{sec:determinant} to compute the mutual information across them, which measures correlations between the two individual regions. We begin with the R\'enyi mutual information
\begin{equation}
I_n(\rho;A,B)=S_n(\rho,A)+S_n(\rho,B)-S_n(\rho,A\cup B)\,,
\end{equation}
which can be split as $I_n(0;A,B)+\Delta I_n(\rho;A,B)$. The defect-free term is known \cite{CFH} and the defect contribution follows from \eqref{eq:RE_hankel}
\begin{equation}\label{eq:MI}
    \Delta I_n(\rho;A,B)=\Delta S_n(\rho,A)+\Delta S_n(\rho,B)-\Delta S_n(\rho,A\cup B)\,.
\end{equation}
Additivity of the vortices \eqref{eq:additivity} means that the three terms in \eqref{eq:MI} are determinants of the same form, built from $\chi_k^{A}$, $\chi_k^{B}$ and their sum, respectively.

\subsection{Mirror pair and long separation asymptotics}

For the mirror pair, write $A=(u,v)$, $\bar A=(-v,-u)$, with $0<u<v$. The defect-free part of the R\'enyi mutual information is
\be \label{eq:free_MI}
I_n(0;A,\bar A)=-\frac{n+1}{6n}\log\eta\,.
\ee
For the defect contribution, there is a cancellation that makes the entropy of the union independent of the coupling, which can be seen directly on the defect worldline.  For the symmetric placement $A\cup\bar A$ one has
\be 
\chi_k^{\bar A}=-\chi_k^{A}\,,
\ee
and $\chi_k^{A\cup\bar A}=0$ due to \eqref{eq:additivity}. Thus, the Hankel operators for $A\cup\bar A$ vanish and replacing in \eqref{eq:RE_hankel} one gets $\Delta S_n(\rho,A\cup\bar A)=0$. The R\'enyi entropy for the mirror region then becomes independent of the reflection coefficient \cite{Mintchev:2020jhc}. Regarding the entropies for $A$ or $\bar A$, a change in the sign of the vortex function amounts to a change in the sign of the replica index $k$ and, since the sum over replicas is symmetric under $k\to-k$, one has $\Delta S_n(\rho,A)=\Delta S_n(\rho,\bar A)=F_n(|\rho|;\eta)$. Then, the defect contribution to the R\'enyi mutual information in this case is simply
\be \label{eq:RMI_mirrors}
\Delta I_n(\rho;A,\bar A)=2F_n(|\rho|;\eta)\,.
\ee
In the limit $n\to1$ this becomes $2F(|\rho|;\eta)$ and gives the contribution of the defect to the mutual information, with $F$ the function plotted in Fig.~\ref{fig:FvsEta}.

Result \eqref{eq:RMI_mirrors} is useful for computing the long-distance expansion for the mutual information. We will evaluate the limit $u\gg v-u$, which is equivalent to $\eta\to1$. For CFTs, this gives a series in inverse powers of the separation distance between the intervals, where the spectrum and structure constants of the underlying theory are encoded in the exponents and coefficients \cite{Cardy:2013nua,Chen:2017hbk}. A defect placed between the intervals is expected to modify the coefficients of this expansion. 

The limit $u\gg v-u$ means small $\chi=i\beta h$ (here $h$ is the vortex field with unit flux) and we can expand the Hankel operator as
\be 
X_{i\beta}=2i\beta \Pi_-h\Pi_++\mathcal{O}(h^2)\,,
\ee
since $\Pi_-\Pi_+=0$. Thus, the logarithm in \eqref{eq:F_hankel} gives
\be 
\log\mathrm{Det}\of{\Pi_+-|\rho|^2X_{i\beta}^\dagger X_{i\beta}}=-4|\rho|^2\beta^2\,\mathrm{Tr}\of{\Pi_+ h\Pi_- h\Pi_+}+\mathcal{O}(h^3)\,.
\ee
The trace can be computed in Fourier space as $\mathrm{Tr}\of{\Pi_+h\Pi_-h\Pi_+}=\sum_{m\geq1}m(\hat h_m)^2$, which can then be explicitly summed using \eqref{eq:chi_m} for unit flux, giving $-\frac{1}{4}\log\eta$. Replacing back in \eqref{eq:F_hankel} and performing the integral we find
\be 
F(|\rho|;\eta)=\frac{|\rho|^2}{6}\log\eta+\mathcal{O}(h^4)\,.
\ee
Inserting this in $\Delta I = 2F$, adding the defect-free contribution \eqref{eq:free_MI} at $n = 1$, and taking the $\eta\to1$ limit, we obtain
\be \label{eq:MI_long}
I(\rho;A,\bar A)=\frac{1-|\rho|^2}{3}\,(1-\eta)+\mathcal{O}((1-\eta)^2)\,.
\ee
Thus we see that the mutual information in the long-distance limit encodes data from the defect on the resulting series. More concretely, the leading term of \eqref{eq:MI_long} gives the transmission probability $|\tau|^2=1-|\rho|^2$.

\subsection{Perfectly reflecting defect}

We next consider perfect reflection, with each interval contained in one of the two open half-lines. The individual entropies are
\be
\begin{aligned} \label{eq:S_A_rho=1}
S_n(|\rho|=1,A)&=\frac{n+1}{6n}\log\of{\frac{v_1-u_1}{\epsilon}}+\frac{n+1}{12n}\log\of{\frac{4u_1v_1}{(u_1+v_1)^2}},\\
S_n(|\rho|=1,B)&=\frac{n+1}{6n}\log\of{\frac{v_2-u_2}{\epsilon}}+\frac{n+1}{12n}\log\of{\frac{4u_2v_2}{(u_2+v_2)^2}},
\end{aligned}
\ee
while the R\'enyi entropy for the union is
\be\label{eq:S_AB_rho=1}
S_n(|\rho|=1,A\cup B)=\frac{n+1}{12n}\off{-\sum_{\substack{i,j=1\\ i\neq j}}^4\sigma_i\sigma_j\log\frac{|x_i-x_j|}{\epsilon}+\sum_{i,j=1}^4\sigma_i\sigma_j\log\frac{|x_i|+|x_j|}{\epsilon}}.
\ee
As stated previously, this gives the result of \cite{Rottoli:2022plr} when both intervals lie on the same side of the defect. Instead, when $u_1<v_1<0$ and $0<u_2<v_2$, the contributions that combine the endpoints of different intervals cancel in \eqref{eq:S_AB_rho=1} since $|x_i|+|x_j|=|x_i-x_j|$ when $x_ix_j<0$. The remaining terms, which combine endpoints of the same interval, precisely arrange into the sum of the individual entropies \eqref{eq:S_A_rho=1}. The $n\to1$ limit can be safely taken and this means that
\be 
I_n(|\rho|=1;A,B)=0\,,\qquad n\geq1,
\ee
when $A$ and $B$ are arbitrarily placed on opposite sides of the defect. So the correlations between the intervals vanish, and the mutual information successfully captures the decoupling of the two half-lines in the perfectly reflecting case.

\section{Two defects: even and odd configurations}\label{sec:two_defects}

In this section we consider two defects at a distance $a$, with couplings of the same magnitude. This amounts to the replacement
\begin{equation}\label{eq:2defects}
    g\,\delta(x)\to g\of{\delta(x+a/2)+\sigma\, \delta(x-a/2)}
\end{equation}
in \eqref{eq:accion}, where $\sigma=\pm1$ is the relative sign between the couplings. Under the reflection $x\to-x$ about the midpoint between the defects, the configuration \eqref{eq:2defects} is even when $\sigma=+1$ and odd when $\sigma=-1$. This distinction is known to determine the sign of the Casimir force. For a scalar or electromagnetic field, two bodies which are mirror images of each other always attract \cite{KennethKlich}, while for a Dirac field a configuration which is odd under the same reflection produces repulsion \cite{FoscoFernandez,FernandezFoscoHansen}. Our aim is to find out how the same distinction manifests itself in the entropies.

The replica construction of Sec.~\ref{sec:renyies} applies verbatim, as long as no endpoint of $V$ coincides with a defect. We label the defects at $x=-a/2$ and $x=a/2$ by $L$ and $R$, respectively, and denote by $\delta_L$ and $\delta_R$ the multiplication by the corresponding $\delta$ functions. With the replacement \eqref{eq:2defects} in \eqref{eq:f_k}, the operator inside the determinant acts on functions on the two worldlines, and it has a $2\times2$ block form. The standard factorization of a block determinant (the same one that leads to the $TGTG$ formula for the Casimir energy \cite{KennethKlich}) yields the exact identity
\begin{align}\label{eq:TGTG}
    \mathrm{Det}\Big(\mathbf{1}+g\,G_k(\delta_L+\sigma\,\delta_R)\Big)=\;&\mathrm{Det}\big(\mathbf{1}+g\,G_k\delta_L\big)\,\mathrm{Det}\big(\mathbf{1}+\sigma g\,G_k\delta_R\big)\nonumber\\
    &\times\mathrm{Det}\Big(\mathbf{1}-\mathcal{T}^{(k)}_L(g)\,G_k\,\mathcal{T}^{(k)}_R(\sigma g)\,G_k\Big)\,,
\end{align}
where $\mathcal{T}^{(k)}_P(g)=g\,\delta_P\,(\mathbf{1}+g\,G_k \delta_P)^{-1}$, with $P=L,R$, is the $\mathcal{T}$-matrix of each defect in the presence of the vortices. The first two factors are the contributions of each defect in the absence of the other. They follow from the results of Sec.~\ref{sec:single} by a translation, and they are even in the coupling. The R\'enyi entropies then become
\begin{equation}\label{eq:two_def_renyi}
    S_n(V)=S_n(0,V)+\Delta S_n^{(L)}(V)+\Delta S_n^{(R)}(V)+\Delta S_n^{\rm int}(V)\,,
\end{equation}
where $\Delta S_n^{(L)}$ and $\Delta S_n^{(R)}$ are given by \eqref{eq:RE_hankel} for each defect, and the whole dependence on $\sigma$ is in the interference term
\begin{equation}\label{eq:Sint}
    \Delta S_n^\text{int}(V)=\frac{1}{1-n}\sum_k\log\frac{\mathcal{D}_k(\sigma)}{\mathcal{D}_0(\sigma)}\,,\qquad
    \mathcal{D}_k(\sigma)\equiv\mathrm{Det}\Big(\mathbf{1}-\mathcal{T}^{(k)}_L(g)\,G_k\,\mathcal{T}^{(k)}_R(\sigma g)\,G_k\Big)\,.
\end{equation}
The entanglement entropy has the same decomposition. Its interference term follows from \eqref{eq:Sint} as in Sec.~\ref{sec:twist}, namely, by evaluating $\log[\mathcal{D}_{i\beta}/\mathcal{D}_0]$ for an imaginary flux $i\beta$ and integrating over $\beta$ with the weight of \eqref{eq:F_hankel}.

In what follows we first show that the relative sign is a particular case of a relative chiral angle between the defects, which only appears in the amplitude for a round trip between them (Sec.~\ref{sec:roundtrip}). We then evaluate the interaction energy exactly (Sec.~\ref{sec:energy}) and the interference term to leading order in the coupling (Sec.~\ref{sec:interference}). Finally, we discuss what can be said beyond perturbation theory, both by adapting the reflection argument of \cite{KennethKlich,FernandezFoscoHansen} to the determinants $\mathcal{D}_k$ (Sec.~\ref{sec:reflection}) and by considering the regimes where the two-defect problem can be solved (Sec.~\ref{sec:beyond}).

\subsection{Relative sign, chiral angle and round trips}\label{sec:roundtrip}

The two values of $\sigma$ belong to a continuous family. Consider the single-particle Hamiltonian
\begin{equation}\label{eq:H_theta}
    H_\theta=-i\gamma_5\,\partial_x+g\,\delta(x+a/2)\,\gamma^0+g\,\delta(x-a/2)\,\gamma^0e^{i\theta\gamma_5}\,,\qquad \gamma_5=\gamma^0\gamma^1=\sigma_3\,,
\end{equation}
which corresponds to a coupling $g\,\bar\psi\,e^{i\theta\gamma_5}\psi$ for the defect $R$. The upper and lower components of $\psi$ are right and left movers, respectively, and they are mixed only at the defects. The relative chiral angle $\theta$ interpolates between the even configuration, $\theta=0$, and the odd one, $\theta=\pi$.

A piecewise chiral rotation transfers the relative angle from the mass term to an interior matching condition. Let $x_*$ be any point between the defects, and define
\begin{equation}\label{eq:W}
    \psi'(x)=W(x)\,\psi(x)\,,\qquad W(x)=\begin{cases}\mathbf{1}\,, & x<x_*\,,\\ e^{i\theta\gamma_5/2}\,, & x>x_*\,.\end{cases}
\end{equation}
Since $\gamma^0$ anticommutes with $\gamma_5$, if $\psi$ is an eigenfunction of $H_\theta$ then $\psi'$ satisfies the equation for $H_0$ with the same energy, everywhere except at $x_*$, where the continuity of $\psi$ becomes the matching condition
\begin{equation}\label{eq:jump}
    \psi'(x_*^+)=e^{i\theta\gamma_5/2}\,\psi'(x_*^-)\,.
\end{equation}
Nothing is reflected at $x_*$: a right mover which crosses it from left to right, and a left mover which crosses it from right to left, are both multiplied by $e^{i\theta/2}$. A particle which goes from one defect to the other and back crosses $x_*$ once in each direction. Therefore, the system with a relative chiral angle $\theta$ is equivalent to the even one, with an extra phase $e^{i\theta}$ in the amplitude for each round trip between the defects. For the odd configuration this phase is $-1$.

This equivalence holds for the entropies of any region. The ground state is Gaussian, and the reduced density matrix of $V$ is determined by the restriction to $V$ of the equal-time correlator $C_{ab}(x,y)=\langle\psi_b^\dagger(y)\psi_a(x)\rangle$. By \eqref{eq:W}, the correlator for the angle $\theta$ is $C_\theta(x,y)=W^\dagger(x)\,C'_0(x,y)\,W(y)$, where $C'_0$ is the correlator of the even configuration with the condition \eqref{eq:jump}. Since $W(x)$ is a unitary matrix at each point, the two restrictions to $V$ have the same spectrum, and therefore
\begin{equation}\label{eq:equivalence}
    S_n(V)\big|_{\theta}=S_n(V)\big|_{\theta=0\,,\;\text{with }\eqref{eq:jump}}
\end{equation}
for every $n$ and every $V$, whether or not it contains $x_*$.

The same phase appears in the scattering by the two defects. Each of them has the coefficients \eqref{eq:reflection} and \eqref{eq:transmission}, and the amplitude for transmission of a particle of momentum $p$ through both is the sum over the number of round trips,
\begin{equation}\label{eq:T2}
    \tau_2(p)=\frac{\tau^2\,e^{ipa}}{1-\rho_L\rho_R\,e^{2ipa}}\,,\qquad \rho_L\rho_R=-|\rho|^2\,e^{i\theta}\,,
\end{equation}
where the numerator fixes the phase convention for propagation across the cavity. Each round trip contributes a factor $\rho_L\rho_R\,e^{2ipa}$, and $\rho_L\rho_R=\rho(g)\rho(\sigma g)=-\sigma|\rho|^2$ for the configurations \eqref{eq:2defects}. For these, the transmission probability is
\begin{equation}\label{eq:T2_prob}
    |\tau_2(p)|^2=\frac{\tau^4}{1+2\sigma|\rho|^2\cos(2pa)+|\rho|^4}\,.
\end{equation}

The vortices of the replica construction fit naturally into this picture. Since the dressed propagator \eqref{eq:dressed} is $G_k=e^{\chi_k\gamma_5}G_0\,e^{\chi_k\gamma_5}$, one has
\begin{equation}
    \mathrm{Det}\of{\mathbf{1}+g\,G_k\delta_P}=\mathrm{Det}\of{\mathbf{1}+g\,G_0\,\delta_P\,e^{2\chi_k\gamma_5}},
\end{equation}
and the same holds for the determinant with both defects. Thus, as far as the defects are concerned, the vortices are equivalent to a local chiral transformation of the couplings,
\begin{equation}\label{eq:chiral_coupling}
    g\,\bar\psi\psi\;\to\;g\,\bar\psi\,e^{2\chi_k\gamma_5}\psi\,,
\end{equation}
on each worldline, with the field free otherwise. For the imaginary flux $i\beta$ which is relevant to the entanglement entropy this is a rotation: the defects $L$ and $R$ acquire the time-dependent chiral angles $2\beta h_L(t)$ and $2\beta h_R(t)$, where
\begin{equation}\label{eq:h_pm}
     h_{\substack{L\\R}}(t)=\frac{1}{2}\sum_{i=1}^N\log\frac{t^2+(v_i\pm a/2)^2}{t^2+(u_i\pm a/2)^2}
\end{equation}
is the function \eqref{eq:chi}, for unit flux, on each of the two worldlines. Through the difference $h_L(t)-h_R(t')$, the twist changes the relative chiral angle between the defects, by an amount which depends on the times at which the particle leaves each of them. The interference term in the entropy measures the response to this change.

\subsection{Interaction energy}\label{sec:energy}

In the absence of vortices the determinant $\mathcal{D}_0$ is diagonal in the frequency $\omega$ along the worldlines, and it can be evaluated in closed form for any $\theta$. For each frequency, the determinant over the Dirac indices is $1+|\rho|^2e^{\pm i\theta}e^{-2a|\omega|}$, with the sign of the phase given by the sign of $\omega$. This is the denominator of \eqref{eq:T2} at imaginary momentum. For a Euclidean time interval of length $T$, $\log\mathcal{D}_0=-T\,E_{\rm int}$, and then
\begin{equation}\label{eq:E_int}
    E_{\rm int}(\theta)=-\int_0^\infty\frac{\dd\omega}{2\pi}\,\log\Big|1+|\rho|^2e^{i\theta}e^{-2a\omega}\Big|^2=\frac{1}{2\pi a}\,{\rm Re}\,{\rm Li}_2\of{-|\rho|^2e^{i\theta}}\,.
\end{equation}
In particular,
\begin{equation}\label{eq:E_even_odd}
    E_{\rm int}\big|_{\sigma=+1}=\frac{{\rm Li}_2(-|\rho|^2)}{2\pi a}<0\,,\qquad
    E_{\rm int}\big|_{\sigma=-1}=\frac{{\rm Li}_2(|\rho|^2)}{2\pi a}>0\,,
\end{equation}
for $|\rho|>0$. The force is attractive for the even configuration and repulsive for the odd one, in agreement with the theorem of \cite{FernandezFoscoHansen}, and the second expression in \eqref{eq:E_even_odd} is the one found there for this configuration. For perfectly reflecting defects they become $-\pi/(24a)$ and $\pi/(12a)$, respectively, and to leading order in the coupling $E_{\rm int}=-\sigma g^2/(2\pi a)$. Moreover, since $\partial_\theta E_{\rm int}=\arg\big(1+|\rho|^2e^{i\theta}\big)/(2\pi a)$, the energy increases monotonically with $\theta$ in $[0,\pi]$: the even and odd configurations are, respectively, the minimum and the maximum of the interaction energy with respect to the relative chiral angle.

\subsection{Interference term to leading order}\label{sec:interference}

To second order in the coupling, $\log\mathcal{D}_k(\sigma)=-\sigma g^2\,\mathrm{Tr}\off{\delta_L G_k\,\delta_R G_k}+\mathcal{O}(g^4)$. Evaluating the trace with \eqref{eq:dressed} gives
\begin{equation}\label{eq:mixed_trace}
    \mathrm{Tr}\off{\delta_LG_k\,\delta_RG_k}=-\frac{1}{2\pi^2}\int\dd t\dd t'\;\frac{\cosh\off{\frac{2k}{n}D(t,t')}}{(t-t')^2+a^2}\,,\qquad D(t,t')=h_L(t)-h_R(t')\,.
\end{equation}
There is no singularity at $t=t'$, and no prescription is required. The term which is independent of the vortices reproduces the leading order of \eqref{eq:E_int}, and it cancels in \eqref{eq:Sint}. Using $\sum_k\cosh(2kD/n)=\sinh D/\sinh(D/n)$, the interference term in the R\'enyi entropy becomes
\begin{equation}\label{eq:S_int}
    \Delta S_n^{\rm int}=-\sigma\frac{g^2}{2\pi^2}\int\dd t\dd t'\;\frac{1}{(t-t')^2+a^2}\;\frac{1}{n-1}\off{\frac{\sinh D}{\sinh(D/n)}-n}+\mathcal{O}(g^4)\,,
\end{equation}
which for $n\to1$ reduces to\footnote{Taking this limit implicitly relies on an analytic continuation in the R\'enyi index $n$. At order $g^2$, the naive continuation can be justified as follows. The sum over replicas can be performed explicitly for each term of the expansion of \eqref{eq:RE_fs} in powers of $g^2$, and the naive continuation of the leading term coincides with the term of order $g^2$ in the expansion of \eqref{eq:F_hankel}, which was derived without any continuation in $n$.}
\begin{equation}\label{eq:S_int_EE}
    \Delta S_{\rm EE}^{\rm int}=-\sigma\frac{g^2}{2\pi^2}\int\dd t\dd t'\;\frac{D\coth D-1}{(t-t')^2+a^2}+\mathcal{O}(g^4)\,.
\end{equation}
Each $h_P$ is bounded and decays as $t^{-2}$. The subtracted numerators are bounded by a constant times $D^2$, and integration of $[(t-t')^2+a^2]^{-1}$ over either time gives $\pi/a$. This proves absolute convergence. The function of $D$ in \eqref{eq:S_int} is nonnegative for every $n>1$, and so is the one in \eqref{eq:S_int_EE}. Therefore, to this order, the sign of the interference term is the same for any region $V$, and it is the sign of the interaction energy: the interference between the defects lowers the entropy for the even configuration, where they attract, and raises it for the odd one, where they repel.

The origin of this correlation becomes clear in terms of the chiral angle. For the Hamiltonian \eqref{eq:H_theta} and an imaginary flux $i\beta$, the same calculation gives
\begin{equation}\label{eq:W_theta}
    \log\frac{\mathcal{D}_{i\beta}(\theta)}{\mathcal{D}_0(\theta)}=\frac{g^2}{2\pi^2}\int\dd t\dd t'\;\frac{\cos\off{\theta-2\beta D(t,t')}-\cos\theta}{(t-t')^2+a^2}+\mathcal{O}(g^4)\,,
\end{equation}
namely, the leading term of the interaction energy, $-g^2\cos\theta/(2\pi a)$, with the relative angle shifted by the twist, as anticipated at the end of Sec.~\ref{sec:roundtrip}. Only the part which is even in $\beta$ survives the integration which leads to the entanglement entropy, and the result is \eqref{eq:S_int_EE} with $\sigma$ replaced by $\cos\theta$. For the even configuration the twist takes the relative angle away from the minimum of the energy, and for the odd one away from the maximum. This is why the two contributions have opposite signs, and why to this order both the interaction energy and the interference term in the entropy are proportional to $\cos\theta$.

\subsection{Reflection symmetric regions}\label{sec:reflection}

The proofs of the theorems in \cite{KennethKlich,FernandezFoscoHansen} rely on the fact that, for a configuration with a definite parity, the reflection turns the operator inside the determinant of the $TGTG$ formula into the square of a single operator. We now show that this structure is inherited by the determinants $\mathcal{D}_k$, when the region itself is symmetric.

Let $V$ be invariant under $x\to-x$. From \eqref{eq:chi}, the vortex field is then odd, $\chi_k(x_0,-x_1)=-\chi_k(x_0,x_1)$. Let $\mathcal{J}$ be the reflection acting on spinors, $(\mathcal{J}\psi)(x_0,x_1)=\gamma_0\,\psi(x_0,-x_1)$. Since $\gamma_0$ anticommutes with $\gamma_1$ and $\gamma_5$, the dressed propagator \eqref{eq:dressed} is invariant, $\mathcal{J}G_k\mathcal{J}=G_k$: in spite of the vortices, each replica sector is reflection symmetric. In particular, $h_R=-h_L$ and $\mathcal{T}^{(k)}_R(g)=\mathcal{J}\,\mathcal{T}^{(k)}_L(g)\,\mathcal{J}$. On the other hand, $G_k\delta_P$ changes sign under conjugation with $\gamma_5$, so that $\mathcal{T}^{(k)}_P(-g)=-\gamma_5\,\mathcal{T}^{(k)}_P(g)\,\gamma_5$. Both determinants in \eqref{eq:Sint} can then be written in terms of operators on the worldline of the defect $L$ alone. We write $\chi\equiv\chi_k$ on that worldline, and $\mathcal{T}\equiv\mathcal{T}^{(k)}_L(g)$. The part of the propagator which connects the two worldlines, composed with the reflection, becomes $i\gamma_5\,\mathcal{N}_k$, with
\begin{equation}\label{eq:calN}
    \mathcal{N}_k=e^{\chi\gamma_5}\off{\frac{1+\gamma_5}{2}\,\Pi_-+\frac{1-\gamma_5}{2}\,\Pi_+}e^{-a|\omega|}\,e^{\chi\gamma_5}\,,
\end{equation}
where $\Pi_\pm$ are the projectors onto positive and negative frequencies of App.~\ref{app:hankel}, and $e^{-a|\omega|}$ is the multiplication by that function in frequency space. For real flux, $\mathcal{N}_k$ is a positive operator. This is the fermionic counterpart of the positivity of the free propagator between a body and its mirror image, which is the main ingredient in \cite{KennethKlich}. Inserting $G_{LR}\mathcal J=i\gamma_5\mathcal N_k$ in the round-trip determinant, and using $[\gamma_5,\mathcal N_k]=0$, gives
\begin{equation}\label{eq:KK_form}
    \mathcal{D}_k(+1)=\mathrm{Det}\of{\mathbf{1}+\mathcal{Y}_k^2}\,,\qquad
    \mathcal{D}_k(-1)=\mathrm{Det}\of{\mathbf{1}-\mathcal{Z}_k^2}\,,
\end{equation}
with
\begin{equation}\label{eq:YZ}
    \mathcal{Y}_k=\mathcal{N}_k^{1/2}\,\mathcal{T}\gamma_5\,\mathcal{N}_k^{1/2}\,,\qquad
    \mathcal{Z}_k=\mathcal{N}_k^{1/2}\,\mathcal{T}\,\mathcal{N}_k^{1/2}\,.
\end{equation}
On the worldline the operator $G_k\delta_L$ is anti-Hermitian, see \eqref{eq:app_hilbert}. Therefore $\mathcal{T}\gamma_5$ is Hermitian, and so is $\mathcal{Y}_k$, while $\mathcal{T}$ need not be Hermitian.

For the even configuration, \eqref{eq:KK_form} is the form required by the reflection argument: $\mathcal{D}_k(+1)\geq1$ for every real flux, with a common finite-time regulator. A bound on the determinant alone gives no bound on its derivative with respect to the separation. Without vortices, $\mathcal{Y}_0^2$ and $\mathcal{Z}_0^2$ are both diagonal in frequency, with the same nonzero eigenvalues $|\rho|^2e^{-2a|\omega|}$, and \eqref{eq:KK_form} reproduces \eqref{eq:E_even_odd}. Reversing the relative sign then amounts to $\mathcal{Y}_0^2\to-\mathcal{Y}_0^2$, which is the factor $-1$ per round trip of Sec.~\ref{sec:roundtrip}. In the presence of the vortices, instead, $\mathcal{T}$ mixes the two chiralities, and there is no corresponding Hermitian-square argument for $\mathcal{Z}_k^2$.

The representation \eqref{eq:KK_form} is exact, but it does not determine the sign of the interference term by itself. The reason is that the theorem controls the sign of $\log\mathcal{D}_k$, which is dominated by the term proportional to the interaction energy, whereas the entropy depends on the finite difference $\log\mathcal{D}_k-\log\mathcal{D}_0$. This is a comparison between two operators which are both of the form required by the theorem, namely, $\mathcal{Y}_k^2$ and $\mathcal{Y}_0^2$, and it would require a monotonicity property with respect to the flux which does not follow from reflection symmetry. At order $g^2$ the change in $\log\mathcal D_k(+1)$ is proportional to the integral of $\cosh(2kD/n)-1$ in \eqref{eq:mixed_trace}, with $D=h_L(t)+h_L(t')$. This establishes the perturbative sign directly. The symmetry therefore leaves the sign of the finite entropy difference open beyond leading order.

\subsection{Beyond leading order}\label{sec:beyond}

Two limits admit a direct analysis for an exterior interval. They show that, for a region which is not reflection symmetric, the correlation between the sign of the interference term and the sign of the force is a property of weak coupling.

Consider an exterior interval $V=(u,v)$ with $a/2<u<v$. Take $d=u-a/2$ large compared with $a$ at fixed $v/u$, so that $\eta$ is measured relative to the midpoint. The entropies are then determined by wavelengths of order $d$, for which the pair acts as a single defect. For the odd configuration \eqref{eq:T2_prob} gives $|\tau_2|^2\to1$ when $pa\ll\tau^2$: the two defects compensate each other, which reflects the property $U(g)\,U(-g)=\mathbf{1}$ of the matching matrices \eqref{salto}. For the even one $|\tau_2|^2\to\tau^4/(1+|\rho|^2)^2$ when $pa\ll1$, and the pair is equivalent to a defect with matching matrix $U(g)^2$, namely, with the larger reflection coefficient
\begin{equation}\label{eq:R_eff}
    |\rho_{\rm eff}|=\frac{2\,|\rho|}{1+|\rho|^2}\,.
\end{equation}
To leading order in the large-distance limit, the total contribution of the defects vanishes for $\sigma=-1$, when $d\gg a/\tau^2$, and it is the one of a single defect, \eqref{eq:RE_hankel}, with $|\rho|$ replaced by $|\rho_{\rm eff}|$, for $\sigma=+1$, when $d\gg a$. For a single interval, in terms of the function $F_n$ of \eqref{eq:scaling}, this means
\begin{equation}\label{eq:far}
    \Delta S_n^{\rm int}\big|_{\sigma=-1}\sim-2F_n(|\rho|;\eta)\,,\qquad
    \Delta S_n^{\rm int}\big|_{\sigma=+1}\sim F_n(|\rho_{\rm eff}|;\eta)-2F_n(|\rho|;\eta)\,,
\end{equation}
as $d\to\infty$. The single-defect correction is nonpositive. For real replica flux, put $\mathcal{M}=e^{2\chi_k}$. The Schur complement of the positive multiplier $\mathcal{M}$ gives $T(\mathcal{M}^{-1})\geq T(\mathcal{M})^{-1}$. Thus $T(\mathcal{M}^{-1})T(\mathcal{M})$ is similar to a positive operator bounded below by one. By \eqref{eq:app_toeplitz} the operator in \eqref{eq:RE_hankel} interpolates linearly in $|\rho|^2$ between the identity and this product, so its logarithm is nonnegative and the factor $1/(1-n)$ fixes the entropy sign. For the von Neumann entropy the sign follows directly from \eqref{eq:F_hankel}, since $X_{i\beta}$ is a compression between two subspaces of a unitary multiplier. For weak coupling $F_n$ is proportional to $|\rho|^2$, and the two expressions in \eqref{eq:far} are opposite to each other, in agreement with \eqref{eq:S_int}. However, $|\rho_{\rm eff}|$ saturates when $|\rho|\to1$, and the second expression then tends to $-F_n(1;\eta)>0$. For the von Neumann entropy, the zero of the large-distance expression occurs at $|\rho|\simeq0.646$, $0.658$ and $0.671$ for $\eta=8/9$, $1/2$ and $1/5$, respectively. These values follow by inserting the Fourier matrices \eqref{eq:app_matrix} in \eqref{eq:F_hankel} and solving $F(|\rho_{\rm eff}|;\eta)=2F(|\rho|;\eta)$.

The second limit is perfect reflection, $|\rho|=1$, where the line splits into three independent systems and an exterior region belongs to a single half-line. A region on one side of the pair is then insensitive to the farther defect, so that the interference term cancels the contribution which that defect would have by itself. This contribution is negative, and therefore the interference term is positive for both values of $\sigma$, for any distance between the region and the defects. For the even configuration this agrees with the limit $|\rho|\to1$ of \eqref{eq:far}. For the odd one the two limits do not commute, because the distance $a/\tau^2$ required by \eqref{eq:far} diverges; its meaning is discussed below.

Hence, for a region on one side of the defects and strong coupling, the sign of the interference term is no longer tied to the parity of the configuration. This is consistent with the discussion of Sec.~\ref{sec:reflection}: the reflection argument requires the region to share the symmetry of the defects and, even then, it yields the structure \eqref{eq:KK_form} rather than a sign.

The relative sign does have a qualitative effect at strong coupling, of a different kind, for regions inside or close to the cavity between the defects. The transmission \eqref{eq:T2_prob} has resonances, $|\tau_2|=1$, at $pa=(m+\frac{1}{2})\pi$ for $\sigma=+1$ and at $pa=m\pi$ for $\sigma=-1$, with $m$ an integer. When $|\rho|\to1$ they become the levels of the cavity between two perfectly reflecting walls. For the even configuration the lowest level is at $p=\pi/(2a)$, and the cavity has a gap. For the odd one there is a level at zero energy: the boundary conditions at the two walls are then satisfied by a constant spinor, and the ground state of the decoupled cavity is twofold degenerate. For the isolated odd cavity, the occupation of this zero mode must be specified when choosing a ground state. At small finite transmission the pole of \eqref{eq:T2} closest to zero lies at $p=-i\kappa$, with $\kappa=-\log|\rho|^2/(2a)=\tau^2/(2a)+\mathcal{O}(\tau^4/a)$. Its inverse gives the length scale in the far-field condition for the odd pair. The resonance position and width alone do not determine the entropy of a region containing the cavity.

\section{Conclusions}\label{sec:conclusions}

We have computed the contribution of semitransparent $\delta$-like defects to the R\'enyi and entanglement entropies of a massless Dirac field in $1+1$ dimensions, for regions whose endpoints lie away from the defects. For a single defect, the vortex representation of the replica boundary conditions reduces this contribution to a Fredholm determinant on the defect worldline, built from Hankel operators whose symbol is fixed by the endpoints of the region: \eqref{eq:RE_hankel} for integer R\'enyi index and \eqref{eq:F_hankel} for the von Neumann entropy. The second expression follows from the twist operator at imaginary flux, with no analytic continuation in the R\'enyi index. Both are exact in the coupling, which enters only through the reflection probability $|\rho|^2$, and both hold for any finite union of intervals. They imply that the defect cannot increase the entropy of a region. At perfect reflection the determinant is of Szeg\H{o}--Widom type, and the closed expression \eqref{eq:RE_g2} in terms of the endpoints reproduces the known half-line results. For intermediate reflection probabilities the Fourier coefficients of the symbol decay exponentially, so that a small truncation of the Hankel matrices suffices, and the resulting single-interval function $F(|\rho|;\eta)$ agrees with an independent lattice calculation. A question we leave open is the origin of the symmetry of the defect contribution
$\Delta S_n$ under reflections of the interval endpoints through the defect,
discussed at the end of Section~\ref{sec:single}, which is not guaranteed by conformal invariance
and is reminiscent of the modular transformations of cross-ratios on the torus.

Since the vortex function is additive over the components of the region, the same determinants give the mutual information. For an interval and its mirror image with respect to the defect the vortex function vanishes on the worldline. The entropy of the union is then independent of the coupling, and the contribution of the defect to the mutual information is $2F_n(|\rho|;\eta)$, twice the single-interval function. When the intervals are very far apart ($\eta\to1$), adding the defect-free part to the defect contribution gives a mutual information proportional to the transmission probability $|\tau|^2$. For arbitrary intervals at perfect reflection the mutual information between intervals on opposite sides of the defect vanishes for every $n$, as it must for two decoupled half-lines.

For two defects with couplings of equal magnitude, the relative sign is a particular value of a relative chiral angle $\theta$, whose only effect is a phase $e^{i\theta}$ in the amplitude for a round trip between them. This phase fixes the interaction energy \eqref{eq:E_int}, which is minimal for the even configuration and maximal for the odd one. The entropies split into the two single-defect terms and an interference term, which carries the whole dependence on $\theta$. To second order in the coupling the twist acts as a shift of the relative angle, and the interference term is proportional to $\cos\theta$, with a coefficient of definite sign for any region: the interference lowers the entropy when the defects attract and raises it when they repel. This correspondence between the two signs is a property of weak coupling. For an interval outside the pair and far from it, the even pair acts as a single defect with the reflection coefficient \eqref{eq:R_eff}, while the odd one becomes transparent. The interference term of the even configuration then changes sign at an intermediate reflection coefficient, $|\rho|\simeq0.65$ for the von Neumann entropy, with a weak dependence on the cross-ratio. At perfect reflection the nearer defect screens the farther one, and the interference term is positive for both configurations, at any distance.

When the region shares the reflection symmetry of the pair, each replica sector is itself reflection symmetric and the round-trip determinants take the form \eqref{eq:KK_form}. For the even configuration this is the Hermitian square on which the theorems about the sign of the Casimir force rely. It bounds each determinant separately, whereas the entropy depends on the variation of the determinant with the flux. The sign of the interference term beyond second order therefore remains open, even for symmetric regions, and settling it requires either a monotonicity property with respect to the flux or a nonperturbative evaluation of the determinants $\mathcal{D}_k$. The same evaluation is needed for regions which contain the cavity or lie close to it at strong coupling, where the odd configuration develops a zero mode in the limit of perfect reflection and the scattering data alone do not determine the entropy.

\section*{Acknowledgements}

We thank Gonzalo Torroba for discussions and encouragement. This work is supported by ANPCyT, CONICET and UNCuyo. 

\appendix

\section{Details on Hankel operators} \label{app:hankel}

In this Appendix we show how the functional determinant \eqref{eq:f_k}, for a single defect at the origin, can be taken to the forms \eqref{eq:lambda} and \eqref{eq:RE_hankel} by manipulating the operators inside the determinant, with no reference to the expansion in powers of $g$. To lighten the notation we write $\chi\equiv\chi_k$, $G\equiv G_k$ and $K\equiv K_k$ throughout.

\subsection{Reduction to the worldline of the defect}

The operator $G\delta_0$ in $f_k(g,V)=\mathrm{Det}\of{\mathbf{1}+g\,G\delta_0}$ only involves the values of the functions it acts on at $x_1=0$. By the identity $\mathrm{Det}(1+AB)=\mathrm{Det}(1+BA)$, the determinant then reduces to one over spinors which depend on $t\equiv x_0$ alone, with a kernel given by the propagator with both arguments on the worldline of the defect,
\begin{equation}\label{eq:app_S_line}
    G(t,t')=\frac{1}{2}\,e^{\chi(t)\gamma_5}\,\gamma_0\,\frac{1}{\pi}\,\frac{1}{t-t'}\,e^{\chi(t')\gamma_5}\,.
\end{equation}
The singularity at $t=t'$ is a principal value. Indeed, for a point at a small distance $x_1$ from the worldline the free propagator has, besides the term in \eqref{eq:app_S_line}, another one proportional to $\gamma_1 x_1/[(t-t')^2+x_1^2]$, which tends to $\pm\pi\gamma_1\delta(t-t')$ when $x_1\to0^\pm$. The symmetric prescription of Sec.~\ref{sec:potencial} averages over both sides, and this term cancels. Therefore, on the worldline,
\begin{equation}\label{eq:app_hilbert}
    G=\frac{1}{2}\,e^{\chi\gamma_5}\,\gamma_0\,\mathcal{H}\,e^{\chi\gamma_5}\,,\qquad
    (\mathcal{H}\varphi)(t)=\frac{1}{\pi}\,\mathrm{P}\!\!\int\dd t'\,\frac{\varphi(t')}{t-t'}\,,
\end{equation}
where $\mathcal{H}$ is the Hilbert transform, which satisfies $\mathcal{H}^2=-1$, and $\chi$ acts as a multiplication operator. In the representation $\gamma_0=\sigma_1$, $\gamma_5=\sigma_3$ the operator is off-diagonal in the spinor indices,
\begin{equation}
    \mathbf{1}+g\,G=\begin{pmatrix} 1 & \frac{g}{2}\,e^{\chi}\mathcal{H}e^{-\chi}\\[4pt] \frac{g}{2}\,e^{-\chi}\mathcal{H}e^{\chi} & 1\end{pmatrix},
\end{equation}
and the formula for the determinant of a block matrix gives
\begin{equation}\label{eq:app_detF}
    f_k(g,V)=\mathrm{Det}\of{1-\frac{g^2}{4}\,K}\,,\qquad K=e^{\chi}\,\mathcal{H}\,e^{-2\chi}\,\mathcal{H}\,e^{\chi}\,,
\end{equation}
where the determinant is now over scalar functions of $t$, as in \eqref{eq:F_k}. Without vortices $K=\mathcal{H}^2=-1$, so that $f_0(g,V)=\mathrm{Det}\of{1+g^2/4}$, and the ratio of the two determinants is
\begin{equation}\label{eq:app_ratio}
    \frac{f_k(g,V)}{f_0(g,V)}=\mathrm{Det}\of{1-\lambda\of{1+K}}\,,\qquad \lambda=\frac{g^2/4}{1+g^2/4}\,,
\end{equation}
which is \eqref{eq:lambda}. Neither $f_k$ nor $f_0$ is finite by itself, but the ratio is, because $1+K$ is a trace class operator: it is similar to $\mathcal{H}\,[e^{-2\chi},\mathcal{H}]\,e^{2\chi}$, and the Cayley map below makes the multiplier smooth on the compact circle. In the circle basis the off-diagonal blocks of its commutator with $\mathcal H$ have absolutely summable matrix elements, hence are trace class.

\subsection{Projectors and Hankel form}

The Hilbert transform is diagonal in Fourier space, $\mathcal{H}\,e^{i\omega t}=-i\,\mathrm{sgn}(\omega)\,e^{i\omega t}$. Hence
\begin{equation}\label{eq:app_R}
    \mathcal{H}=-iR\,,\qquad R=\Pi_+-\Pi_-\,,
\end{equation}
where $\Pi_\pm$ are the projectors onto positive and negative frequencies, with $\Pi_++\Pi_-=1$ and $R^2=1$. Let $\mathcal{M}=e^{2\chi}$, as a multiplication operator. Conjugating $K$ with $e^{\chi}$, which does not change the determinant, \eqref{eq:app_ratio} becomes
\begin{equation}\label{eq:app_B}
    \mathrm{Det}\of{1-\lambda\of{1+K}}=\mathrm{Det}\of{1-\lambda+\lambda\,B}\,,\qquad B=R\,R'\,,\quad R'=\mathcal{M}^{-1}R\,\mathcal{M}\,.
\end{equation}
Both $R$ and $R'$ square to one, so that $R\,B\,R=R'R=B^{-1}$, and the determinant is invariant under $B\to B^{-1}$. Multiplying the two expressions,
\begin{equation}\label{eq:app_square}
    \off{\mathrm{Det}\of{1-\lambda+\lambda\,B}}^2=\mathrm{Det}\of{1-\lambda(1-\lambda)\of{2-B-B^{-1}}}=\mathrm{Det}\of{1-|\rho|^2\of{Q-\Pi_+}^2}\,,
\end{equation}
where we used $2-RR'-R'R=(R'-R)^2$, wrote $R'=2Q-1$ with $Q=\mathcal{M}^{-1}\Pi_+\mathcal{M}$, and identified $4\lambda(1-\lambda)=g^2/(1+g^2/4)^2=|\rho|^2$, the reflection probability of \eqref{eq:reflection}. The coupling thus enters only through $|\rho|$.

The operator $(Q-\Pi_+)^2$ commutes with $\Pi_+$, since $\Pi_+(Q-\Pi_+)^2=\Pi_+-\Pi_+Q\,\Pi_+=(Q-\Pi_+)^2\,\Pi_+$. It is therefore block diagonal, and its two blocks are
\begin{align}\label{eq:app_blocks}
    \Pi_+\of{Q-\Pi_+}^2\Pi_+&=\Pi_+\mathcal{M}^{-1}\Pi_-\,\mathcal{M}\,\Pi_+=Y X\,,\notag\\
    \Pi_-\of{Q-\Pi_+}^2\Pi_-&=\Pi_-\mathcal{M}^{-1}\Pi_+\,\mathcal{M}\,\Pi_-\,,
\end{align}
with $X=\Pi_-\mathcal{M}\,\Pi_+$ and $Y=\Pi_+\mathcal{M}^{-1}\Pi_-$ the operators defined in \eqref{eq:XY}. The determinant in \eqref{eq:app_square} is the product of the determinants of the two blocks, and these are equal: $\chi$ is even in $t$, and the reflection $t\to-t$ leaves $\mathcal{M}$ invariant while it exchanges $\Pi_+$ and $\Pi_-$. Taking the square root, with the sign fixed by continuity from $\lambda=0$, we obtain
\begin{equation}\label{eq:app_hankel}
    \frac{f_k(g,V)}{f_0(g,V)}=\mathrm{Det}\of{\Pi_+-|\rho|^2\,Y X}\,,
\end{equation}
which is \eqref{eq:RE_hankel}. Note that, since $\Pi_++\Pi_-=1$,
\begin{equation}\label{eq:app_toeplitz}
    \Pi_+-Y X=\Pi_+\mathcal{M}^{-1}\Pi_+\,\mathcal{M}\,\Pi_+=T(\mathcal{M}^{-1})\,T(\mathcal{M})\,,\qquad T(\mathcal{M})\equiv\Pi_+\mathcal{M}\,\Pi_+\,,
\end{equation}
which is the operator in \eqref{eq:toeplitz}, relevant to a perfectly reflecting defect.

\subsection{Mapping to the circle}

The derivation above only uses \eqref{eq:app_R}, and it does not depend on how the projectors are realized. To evaluate the determinants it is convenient to map the line to the unit circle by the Cayley transformation $t=\tan(\phi/2)$, using any common length unit for $t$ and the endpoints, $-\pi<\phi<\pi$. A function of positive frequency extends analytically to the upper half of the complex $t$ plane, which is mapped to the interior of the unit disk in the variable $z=e^{i\phi}$. Accordingly, the unitary transformation
\begin{equation}
    \varphi(t)\;\to\;\frac{\sqrt{2}}{1+e^{i\phi}}\;\varphi\big(\!\tan(\phi/2)\big)
\end{equation}
takes the positive frequency functions on the line to the span of $e^{im\phi}$ with $m\geq0$, and the negative frequency ones to the span of $e^{im\phi}$ with $m<0$, while a multiplication operator on the line becomes the multiplication by the same function, composed with the Cayley transformation. In terms of the Fourier coefficients $\widehat{\mathcal{M}}_m=\int_{-\pi}^{\pi}\frac{\dd\phi}{2\pi}\,e^{-im\phi}\mathcal{M}$, the matrix elements in the basis $e^{im\phi}$ are
\begin{equation}\label{eq:app_matrix}
    X_{ab}=\widehat{\mathcal{M}}_{-(a+b+1)}\,,\qquad Y_{ab}=\widehat{(\mathcal{M}^{-1})}_{a+b+1}\,,\qquad T(\mathcal{M})_{ab}=\widehat{\mathcal{M}}_{a-b}\,,\qquad a,b\geq0\,,
\end{equation}
where the negative modes have been labelled by $m=-(a+1)$. Matrices which depend on the sum of the indices, like $X$ and $Y$, are Hankel matrices, and those which depend on their difference are Toeplitz matrices. For endpoints away from the defect the symbol extends analytically to an annulus containing the unit circle. Its coefficients therefore decay exponentially, so that $X$ and $Y$ are concentrated on the first few modes, and \eqref{eq:app_hankel} can be evaluated numerically by truncating them to a finite size.

For the determinant of \eqref{eq:app_toeplitz} there is a closed expression, the Szeg\H{o}--Widom theorem \cite{Widom1976}: if $\mathcal{M}$ is smooth, does not vanish, and has zero winding number around the origin,
\begin{equation}\label{eq:app_SW}
    \log\mathrm{Det}\off{T(\mathcal{M}^{-1})\,T(\mathcal{M})}=\sum_{m=1}^{\infty}m\,\widehat{(\log\mathcal{M})}_m\,\widehat{(\log\mathcal{M})}_{-m}\,.
\end{equation}
Here $\log\mathcal{M}=2\chi$, and the Fourier coefficients of $\chi$ follow from
\begin{equation}
    \frac{1}{2}\log\of{t^2+x^2}=\log\big|1+p\,e^{i\phi}\big|-\log\cos(\phi/2)+\log\frac{|x|+1}{2}\,,\qquad p=\frac{|x|-1}{|x|+1}\,,
\end{equation}
and $\log|1+p\,e^{i\phi}|=\sum_{m\neq0}(-1)^{m+1}p^{|m|}e^{im\phi}/(2|m|)$. Since each interval contributes two vortices of opposite flux, the second term cancels in $\chi$, the third one is a constant, and
\begin{equation}\label{eq:chi_fourier}
    (\widehat{\chi_k})_m=\frac{k}{n}\,\frac{(-1)^{m+1}}{2|m|}\sum_{j=1}^{N}\off{\of{\frac{|v_j|-1}{|v_j|+1}}^{|m|}-\of{\frac{|u_j|-1}{|u_j|+1}}^{|m|}}\,,\qquad m\neq0\,.
\end{equation}
The coefficients are real and even in $m$, and \eqref{eq:app_SW} becomes $4\sum_{m\geq1}m\,\hat\chi_m^2$. The sum over $m$ is a logarithm, $\sum_{m\geq1}(p_ip_j)^m/m=-\log(1-p_ip_j)$, with $1-p_ip_j=2(|x_i|+|x_j|)/[(|x_i|+1)(|x_j|+1)]$, and the factors which depend on a single endpoint drop out because the total flux vanishes, which leads to \eqref{eq:RE_g2}.

\section{Lattice implementation} \label{app:lattice}

We use an open chain of $N_{\rm max}$ spinless sites with unit lattice spacing and a local potential at $i_0=N_{\rm max}/2$. The two Fermi points supply the counterpropagating low-energy modes. We match the lattice impurity to the continuum defect through its Fermi-level reflection probability. The Hamiltonian is
\be 
H=\sum_{i,j}^{N_{\mathrm{max}}}c_i^\dagger M_{ij}c_j\,,\quad M_{ij}=\frac{i}{2}\of{\delta_{i,j-1}-\delta_{i,j+1}}+g_{\mathrm{lat}}\,\delta_{i,i_0}\delta_{j,i_0}\,.
\ee
At half filling, $C_{ij}=\langle c_j^\dagger c_i\rangle$ is the projector onto the lowest $N_{\rm max}/2$ one-particle states. For the even open chains used here this gives
\be \label{eq:Corr}
C=\theta(-M)\,,
\ee
where $\theta$ is the Heaviside step function.

The lattice reflection amplitude depends on momentum. At either Fermi point its magnitude is
\be 
|\rho_{\mathrm{lat}}(0)|=\frac{|g_{\mathrm{lat}}|}{\sqrt{1+g_{\mathrm{lat}}^2}}\,.
\ee
Matching to \eqref{eq:reflection} fixes $|g_{\rm lat}|$. A convenient signed parametrization is
\be 
g_{\mathrm{lat}}=\frac{g}{1-g^2/4}\,.
\ee

\begin{figure}[htbp]
    \centering
    \includegraphics[width=\linewidth]{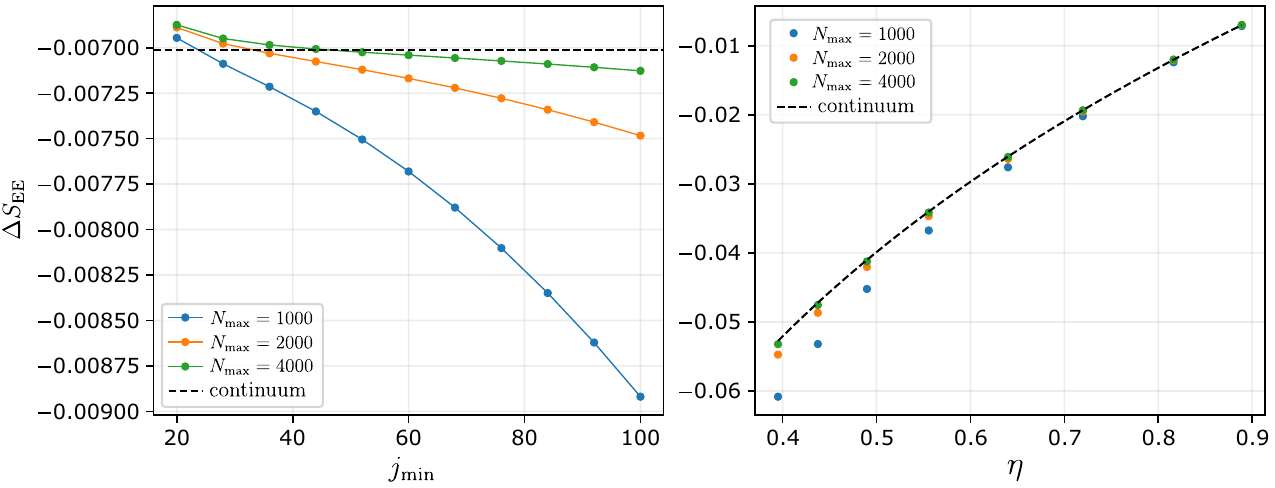}
    \caption{Lattice entropy difference at $|\rho|=0.6$ for three open-chain lengths $N_{\rm max}$. Left: $j_{\max}=2j_{\min}$, so $\eta=8/9$ and the continuum prediction is $-0.00701418$. Right: $j_{\min}=32$ and $j_{\max}$ varies from 64 to 256. Dashed lines give the continuum result.}
    \label{fig:convergence}
\end{figure}

For each interval we restrict the occupied-state projector to the selected sites, evaluate \eqref{eq:SvsC} and subtract the result for the clean chain at the same size and filling. This subtraction cancels the common ultraviolet divergence. The finite chain still exhibits boundary effects and even--odd oscillations. Figure~\ref{fig:convergence} gives an independent convergence check at $g_{\rm lat}=0.75$, for which $|\rho|=0.6$. A site-dependent phase makes the hopping real, so the projector can be computed by diagonalizing a real symmetric tridiagonal matrix. We average the subtracted entropies for the sites $i_0+j_{\min},\ldots,i_0+j_{\max}-1$ and for the same set shifted one site to the right. This reduces the leading even--odd oscillation. Distances in the cross-ratio are measured from the impurity. The continuum curves follow from the Fourier representation \eqref{eq:app_matrix} and the imaginary-flux integral \eqref{eq:F_hankel}. We choose the Cayley length $\sqrt{uv}$, compute the symbol on 1024 equispaced angles, and integrate over $0\leq\beta\leq6$ with 54 Gauss--Legendre nodes, using evenness in $\beta$. We retain 56 Hankel modes in Fig.~\ref{fig:FvsEta} and 28 in Fig.~\ref{fig:convergence}.

\bibliographystyle{unsrturl}
\bibliography{EE}

\end{document}